**Mostovyi Oleksandr**, PhD student, відділ еволюціонуючих інтелектуальних систем
**Мостовий О.С.**, здобувач третього (доктора філософії) рівня вищої освіти, Department of Evolving Intelligent Systems
ORCID: 0009-0006-6687-866X
e-mail: alex@mostovyi.net

V.M. Glushkov Institute of Cybernetics of the National Academy of Sciences of Ukraine, Kyiv
Інститут кібернетики імені В.М. Глушкова НАН України, м. Київ

# ALGEBRAIC MODELING AND VERIFICATION OF ANOMALOUS MACHINE-CODE EXECUTION

# АЛГЕБРАЇЧНЕ МОДЕЛЮВАННЯ ТА ВЕРИФІКАЦІЯ АНОМАЛЬНОГО ВИКОНАННЯ МАШИННОГО КОДУ

*Many security faults in native code surface as anomalous regimes of machine-code execution, which a trace of one run can record. Existing trace analyses give no verdicts proved on the observed path under stated assumptions and separate from unproved ones. The paper builds an algebraic model of AArch64 execution from the trace and gives each embedding of an anomalous-regime pattern one of four verdicts. Each step of a trace with full or partial machine states is mapped into the specification language SPL; unsupported instructions are over-approximated, and a replay tests most assumptions. Under named assumptions, two guarantees are proved. For an unreachable candidate, no run that starts as recorded except for the declared inputs and follows the observed path, with its pinned values, to the trigger reaches the regime. A verified candidate has a witness: from the observed initial state with the witness values, the machine model follows this path into the regime. The method was tested on 19 synthetic traces.*

***Keywords**: machine code, AArch64, execution trace, vulnerability, algebraic specification, bit-vector logic, SMT solver.*

*Багато вразливостей програм, скомпільованих у машинний код, проявляються як аномальні режими його виконання, які можна зафіксувати в трасі одного запуску програми. Наявні методи аналізу таких трас не дають висновків, доведених для спостережуваного шляху за явно сформульованих припущень і відокремлених від результатів, що ґрунтуються на незафіксованих значеннях або неперевіреній семантиці інструкцій. Мета роботи — побудувати за записаною трасою алгебраїчну модель виконання машинного коду AArch64 і на її основі присвоювати кожному входженню шаблону аномального режиму (кандидатові) один із чотирьох вердиктів. Метод поєднує алгебраїчну специфікацію траси мовою SPL системи верифікації SAPLE і перевірку більшості припущень під час відтворення траси на моделі. Кожен крок траси з повним або частковим станом процесора перетворюється на дії специфікації, а непідтримувані інструкції описуються надлишковою апроксимацією, що допускає будь-який їхній результат. Досяжність режиму встановлює розв’язувач за кодуванням шляху в логіці бітових векторів і масивів. За цих припущень щодо траси, семантики, бібліотеки та розв’язувача доведено дві гарантії. Для кандидата зі статусом «недосяжний» жодне виконання, що починається так само, як записане, за винятком оголошених вхідних даних, і проходить спостережуваним шляхом до тригера з тими самими закріпленими значеннями, не досягає аномального режиму. Верифікований кандидат супроводжується свідком — набором значень вхідних даних, незафіксованих регістрів і результатів бібліотечних викликів, за яких модель машини переходить зі спостережуваного початкового стану цим шляхом в аномальний режим. Метод випробувано на 19 синтетичних трасах: вердикти, перевірені за записаними виконаннями, з ними узгодилися, а на трасах без аномального режиму жодного кандидата не верифіковано. Подальші дослідження передбачають моделювання кількох блоків динамічної пам’яті та аналіз трас скомпільованих програм для інших архітектур процесорів.*

## Problem’s Formulation

Many faults of native code appear as an anomalous regime of execution, classified by the Common Weakness Enumeration (CWE) [1]: a wrapped integer used as an allocation size (CWE-190), a store past a heap block (CWE-122), a load from a released block (CWE-416), a null dereference (CWE-476), as in a recent advisory [2], a value changed between check and use (CWE-367). Machine code decides the regime: the width of an arithmetic instruction, the condition flags of a branch, the procedure call standard.

A trace records one run: one regime on one input. The analyst asks whether some input drives the program along this path into the regime, or whether no input that keeps this path and the recorded values can. A structural match of the actions gives neither answer: the recorded values may exclude the regime, the instruction semantics may be incorrect, and the trace may contradict the model, so such matches are reported as alarms that must be checked by analysts. The problem is to decide these two questions for a partially recorded machine-code path with guarantees: to give verdicts whose meaning is a theorem under stated assumptions, and to keep them apart from findings that rest on unchecked semantics or unrecorded values.

## Analysis of recent research and publications

Vulnerability detectors check code with rules, queries or learned models. This paper [3] found that the best of six static C analyzers missed 47—80 % of 192 real vulnerabilities. The study [4] showed that the F1 score of a code language model falls from 68 % to 3 % on accurately labelled, de-duplicated data. The authors of [5] checked taint flows in stripped binaries with a large language model, at 62 % accuracy for integer overflow on Juliet test programs. The reports of such tools carry no proof.

This research [6] traced insertion modeling from the theory of interaction of agents and environments and the algebra of behaviours to its use in the verification and testing of software and hardware and in cybersecurity. The same group described vulnerabilities of binary code as algebraic patterns matched by symbolic modeling [7] and presented the algebraic virtual machine, a behaviour-algebra system for verification and cybersecurity [8]. The study [9] excluded vulnerability scenarios by proving them infeasible on an over-approximating slice of disassembled code. These works analyze programs or models statically, not a recorded run.

Symbolic execution decides path conditions with satisfiability modulo theories (SMT) solvers [10, 11]. The system of [12] checked, along the path of each fuzzer input, every location marked by sanitizer checks: it encoded the fault condition as SMT constraints and either generated an input that triggers the fault or proved the fault infeasible on that path. The tool of [13] filtered static alerts in x86-64 binaries by under-constrained symbolic execution, leaving unknown values of incomplete states free. The authors of [14] measured attacker control over a bug along the path of a known triggering input. None of them works from a partially recorded trace.

Other methods start from one recorded run. The method of [15] reproduced failures by symbolic execution of LLVM intermediate code, steered by a hardware trace of control flow and selected data. The system of [16] tested overflow and use-after-free conditions symbolically along such a trace to locate the root cause of exploits. Both rely on x86 hardware tracing, and neither proves a regime impossible on the path. Predictive analysis soundly derives other runs on the same input by reordering the events of one trace: the method of [17] predicted use-after-free errors in concurrent programs.

Separate works supply or test instruction semantics. The work [18] verified Armv8-A machine code against a Sail model translated from Arm’s specification, and the work [19] derived ARMv8 semantics from the same specification, finding bugs in two existing lifters. The tool of [20] located instructions on which ARM emulators and devices disagree. They give no verdicts on recorded runs.

None of these works proves verdicts on anomalous regimes relative to a partially recorded machine-code path under named assumptions, tests most of these assumptions by a replay of the trace, keeps a separate verdict for findings on unchecked semantics or unrecorded values, and gives a witness for each verified candidate, as verification witnesses do for software verifiers [21].

## Formulation of the study purpose

The purpose of the study is to develop an algebraic model of AArch64 machine-code execution from a recorded trace, with verdicts on anomalous regimes. To achieve it, the following tasks are set:

– to map a trace totally into an algebraic specification with decidable guards and constraints;
– to define its replay as a run-time test of the assumptions;

– to define the path condition, patterns and the four verdicts, and to prove the two provable ones sound on the observed path;

– to implement the method and validate it experimentally.

## Presenting main material

### *1. Trace and its algebraic model*

The machine is given by its locations and step relations, for the integer user-level state of AArch64 [22]. The locations are $L = R \cup \mathbb{B}_{64}$, $R = X \cup \{N, Z, C, O\}$ and $X = \{X_0, \ldots, X_{32}\}$: the general registers $X_0, \ldots, X_{30}$, the stack pointer $X_{31}$ and the program counter $X_{32}$ (width 64), the flags (width 1; $O$ is the overflow flag, written V in Arm and in Listing 1) and the memory bytes (width 8); $\mathbb{B}_w$ is the set of bit-vectors of width $w$, read as unsigned integers. A state $s \in \mathbb{S}$ gives every location $l$ a value $s(l)$ of the width of $l$. A step of an instruction $x$ or a library function $f$ takes a state $s$ to a successor in $x(s) \subseteq \mathbb{S}$ or $f(s) \subseteq \mathbb{S}$: a set, since a step may read registers outside $\mathbb{S}$, and a single state for the instructions of the families below. The frame $W(x)$ or $W(f)$ is the set of locations that a step may change. A program $M$ maps addresses to instructions over flat, total memory. A run is $s = (s_0, \ldots, s_m)$ with $s_i \in x_i(s_{i-1})$ and $x_i = M(s_{i-1}(X_{32}))$ at an instruction step $i \in J^x$, $s_i \in f_i(s_{i-1})$ at a call $i \in J^f$ of $f_i$, and $s_i = s_{i-1}$ at an event $i \in J^e$.

**Definition 1 (trace).** A trace of length $m$ is a tuple of records, and a run $s$ agrees with it when its states take the recorded values:

$$
\begin{gathered}
T = (d_0, I, x_1, d'_1, d_1, \ldots, x_m, d'_m, d_m), \\
s_0(l) = d_0(l),\ l \in \operatorname{dom} d_0, \\
s_{i-1}(l) = d'_i(l),\ l \in \operatorname{dom} d'_i, \quad s_i(l) = d_i(l),\ l \in \operatorname{dom} d_i, \quad i = \overline{1, m},
\end{gathered}
\tag{1}
$$

where $d_0$ — the recorded values of the initial state, given on the recorded locations $\operatorname{dom} d_0 \subseteq L$; $I \subseteq L$ — the declared symbolic inputs; $x_i$, $d'_i$, $d_i$ — the record of step $i$: the $i$-th instruction and the recorded values of the states before and after step $i$, given on the recorded locations $\operatorname{dom} d'_i, \operatorname{dom} d_i \subseteq L$. The program counter is recorded before every step, $X_{32} \in \operatorname{dom} d'_i$, and $d_i(X_{32})$ is the recorded successor. A full-format trace lists every change of a step; a partial-state trace records some registers, the flags and part of the initial memory, with _malloc and _free as events.

The model is a specification in SPL, the language of the verification system SAPLE, whose notation comes from the algebra of behaviours [23] used in insertion modeling [6]. A specification has typed attributes, the attributes of a passive agent, transitions $t$, each with a guard and an effect, in which a havoc assigns an arbitrary value, and behaviours, defined by systems of equations and built from the successful termination done, unexplored (a direction not taken; no completed word passes through it), prefixes $a.B$ with actions $a = t(e_1, e_2, \ldots)$, guarded behaviours $[g]\,B$, choices $B_1 + B_2$ and names $B_k$. A completed word is the sequence of actions on a path from an initial valuation of the attributes to done. The statement branch of SPL (Listing 1) is the guarded choice $[g]\,B_1 + [\neg g]\,B_2$.

The families $r = \overline{1,11}$ are control transfer, memory access, arithmetic, logic, shift, bit field, move, conditional select, `nop`, the allocation functions and the copy functions; the first ten, $r \le 10$, are covered, the tenth trusted under A2. Arithmetic flags follow the pseudocode AddWithCarry.

**Definition 2 (model of a trace).** The model of a trace $T$ is the specification $S(T)$ with the word of actions $w(T)$:

$$
S(T) = (Y, G, B_0), \quad w(T) = a_0 w_1 w_2 \cdots w_m, \tag{2}
$$

where $Y$ — the attributes: the registers and flags $R$, a scratch attribute $X_{33}$ for prepared operands and the memory $\mathbb{M}$, with the initial values of $d_0$, and the attributes of the passive agent libc (the last allocation, release and copy); $G$ — one transition per distinct action; $B_0$ — the behaviour of the agent, given by the equations of Listing 1, whose actions along the observed arms form $w(T)$; $a_0$ — the action that stores the captured bytes of $d_0$ outside $I$; $w_i$ — the actions of step $i$, chosen by the kind of the step:

$$
w_i = \begin{cases}
h_{r_i}(x_i), & i \in J^x \setminus J^u, \\
a_i^f, & i \in J^f, \\
a_i^e, & i \in J^e, \\
u_i, & i \in J^u,
\end{cases}
\tag{3}
$$

where $h_r$ — the lowering of the instruction family $r$; $r_i$ — the family of $x_i$; $a_i^f$ — the call of $f_i$ with its $k_f$ arguments $X_0, \ldots, X_{k_f-1}$ (family 10 or 11); $a_i^e$ — the allocation of a block of the recorded size at the recorded address, or the release of a block; $J^u$ — the instruction steps whose instruction lies in no family, so that no $h_r$ lowers it; $u_i$ — the fallback action of such a step.

The positions of the word $w(T) = a_0 a_1 \cdots a_n$ of (2) are $p = \overline{0, n}$; $a_p$ is the action at $p$ and $i_p$ its step; a shifted or extended operand adds a preparation action, so $n$ may exceed $m$.

A conditional branch contributes its observed direction, guarded by its condition: for the code $z = \overline{0,15}$, the base condition with the index $\lfloor z/2 \rfloor$ in $Z$, $C$, $N$, $O$, $C \wedge \neg Z$, $[N = O]$, $\neg Z \wedge [N = O]$, 1, negated when $z$ is odd and $z \neq 15$, where $[N = O]$ is 1 if $N = O$ and 0 if not; cbz, tbz and their negations compare a register or one of its bits with zero.

The running example (Listing 1) is a hand-written five-step full-format trace: ldr loads a 64-bit word, adds adds 64 to its low 32 bits, b.vs is not taken, malloc receives the sum, and str stores into the new block.

**Listing 1.** The behaviour of the model of the running example

```
B0 =
  init_memory() .
  // step 1 @ 0x401010: ldr x2, [x1, #8]
  ldr_x_imm(X2, X1, 8) .
  // step 2 @ 0x401014: adds w0, w2, #0x40
  adds_w(X0, X2, 64) .
  // step 3 @ 0x401018: b.vs 0x401030
  branch V == 1
    taken:          branch_taken(0x401030) . unexplored
    observed fall:  branch_fall(0x40101c)  . B1 ;
B1 =
  // step 4 @ 0x40101c: bl malloc
  call_malloc(X0) .
  // step 5 @ 0x401020: str x3, [x0, #8]
  str_x_imm(X3, X0, 8) .
  done ;
```

A call of a library function $f$ (malloc, calloc, free, memcpy, memmove, memset, strcpy, strncpy) follows the procedure call standard AAPCS64 [24]: the result is in $X_0$, and the call may change the caller-saved registers and flags $R^c = \{X_1, \ldots, X_{18}, X_{30}, N, Z, C, O\}$ and the memory $L'_f$, the allocator metadata $L^0$ for malloc and all memory for the others. Its transition havocs $X_0$, $R^c$ and, except for malloc, the whole memory, and updates libc. For an instruction outside the families, the fallback $u_i$ assigns arbitrary values to its write set $W_i$, which holds $X_{32}$, the registers of its recorded change, write list and operands, its implicit writes ($X_{30}$ for a call, $X_0, \ldots, X_7$ for svc instruction), the flags, and all memory when it can store or a memory change is recorded; $X_{32}$ is left arbitrary only for a branch-class instruction, and any other fallback leaves it alone.

**Lemma 1 (totality, path, over-approximation, decidability).** (a) Every step that the parser accepts is lowered by (3). (b) If the guards of the observed arms can all hold, together with the effects of the model, from a valuation equal to $d_0$ on $\operatorname{dom} d_0 \setminus I$, and (c) if $W(x_i) \subseteq W_i$ for $i \in J^u$, then, respectively:

$$w(T) \in \mathbb{L}(B_0), \quad s'(l) = s(l),\ s' \in x_i(s),\ l \notin W_i,\ i \in J^u, \tag{4}$$

where $\mathbb{L}(B_0)$ — the completed words of $B_0$ along the observed arms from the valuations equal to $d_0$ on $\operatorname{dom} d_0 \setminus I$; $x_i(s)$ — the successors of a state $s \in \mathbb{S}$ under step $i$; the states equal to $s$ outside $W_i$ are the successors of $s$ under the fallback. That is, the model accepts the observed word, and a fallback allows every result of its instruction. (d) Every guard, effect, pattern constraint (Definition 5) and query (Section 3) is a quantifier-free formula of QF_ABV [25] with widths of at most 128, so satisfiability is decidable and in NP [26].

*Proof (sketch).* (a) A step is a call, an event, a family instruction or a fallback, which accepts every mnemonic. (b) Every transition has the guard 1, so only the guards of branch restrict the observed arms; they hold by hypothesis. (c) A successor $s' \in x_i(s)$ differs from $s$ only in $W(x_i) \subseteq W_i$. (d) Arrays are store chains over the initial memory or a havoc array; read-over-write rewriting, Ackermann’s reduction and bit-blasting give a propositional formula of polynomial size at bounded width.

## ***2. Replay of a trace***

The replay checks the model against the trace.

**Definition 3 (replay and consistency).** The replay of $T$ is the sequence of states $\hat{s}_i$ with known values on the locations $\operatorname{dom} \hat{s}_i$, $\hat{s}_0 = d_0$ on $\operatorname{dom} \hat{s}_0 = \operatorname{dom} d_0$, each step taking the recorded, else the computed, else the previous value:

$$\hat{s}_i(l) = \begin{cases} d_i(l), & l \in \operatorname{dom} d_i, \\ y_i(l), & l \in Y_i \setminus \operatorname{dom} d_i, \\ \hat{s}_{i-1}(l), & l \in \operatorname{dom} \hat{s}_{i-1} \setminus (Y_i \cup U_i \cup \operatorname{dom} d_i), \end{cases} \qquad i = \overline{1, m}, \tag{5}$$

where $y_i(l)$ — the value of $l$ after the actions $w_i$ on $\hat{s}_{i-1}$ completed by $d'_i$ on $\operatorname{dom} d'_i \setminus \operatorname{dom} \hat{s}_{i-1}$, where they compute it or do not write $l$, a havoc taking the recorded value, if any; $Y_i$ — the locations where $y_i$ is given and that do not become unknown; $U_i$ — the locations that become unknown: those that the actions write without a computed value (for malloc also the bytes recorded as changed), and those lost after a memory havoc, a fallback that may store, or, in the partial-state format, an uncomputed value; $\operatorname{dom} \hat{s}_i$ — the locations on which $\hat{s}_i$ is given. A memory access at position $p$ of step $i$ has the computed address $o_p$, the value of its address term $t_p$ on $\hat{s}_{i-1}$ completed by $d'_i$, when the step is neither a fallback nor a mismatch, the registers and flags that it reads are known, and its accesses pair one to one with those of the encoding. Step $i$ is a mismatch, $i \in J^m$, in three cases. First, it is a gap: $i \notin J^e$, $d_i(X_{32}) \neq d'_i(X_{32}) + 4$, and the actions of step $i$ neither write $X_{32}$ nor leave it arbitrary. Second, $i \notin J^u$ and $d'_i(l) \neq \hat{s}_{i-1}(l)$ for some $l \in \operatorname{dom} d'_i \cap \operatorname{dom} \hat{s}_{i-1}$, or $d_i(l) \neq y_i(l)$ for some $l \in \operatorname{dom} d_i$ where $y_i$ is given, or a recorded change hits a location that the model keeps; a conditional branch is also compared with its recorded arm when its guard is unknown. Third, $d'_k(l) \neq \hat{s}_{k-1}(l)$ at a later step $k$ for a register or flag $l$ that step $i$, not a fallback, wrote last. A step that is not a mismatch is unsupported if $i \in J^u$; any other step is unknown if a value that it reads is unknown ($i \in J^r$) and verified if not; $T$ is consistent when $|J^m| = 0$.

The replay tests the assumptions A0-A3 below (Lemma 2), E1 and E2 (Section 5) support A3, and A4 is trusted.

**A0 (fidelity of the trace).** The trace was recorded from a run $s^\circ = (s_0^\circ, \ldots, s_m^\circ)$ of $M$ that agrees with $T$ by (1), the observed run; each step is one instruction $x_i = M(d'_i(X_{32}))$, one library call or an event; the code does not change; in the full format an unlisted location keeps its value.

**A1 (fallback write set).** For $i \in J^u$, $W(x_i) \subseteq W_i$, and an instruction outside the branch class sets $X_{32}$ to $d'_i(X_{32}) + 4$.

**A2 (library contract).** A call of a library function $f$ satisfies $W(f) \subseteq \{X_0, X_{32}\} \cup R^c \cup L'_f$ and returns to the next instruction, a copy function returns the destination, and the program reads no allocator metadata $L^0$; every outcome allowed by this is possible.

**A3 (exactness of the covered families).** For $r \leq 9$, the actions lowered by $h_r$ compute the successor $x_i(s)$ up to $X_{32}$ and change nothing else, in the interpreter of the replay (A3a) and in the encoding (A3b), with the guards, direct targets and fall-through address $d'_i(X_{32}) + 4$ of the instruction; the family 10 updates libc and leaves arbitrary exactly what A2 lets a call change outside $L^0$.

**A4 (solver).** The answer 0 means that the query is unsatisfiable; with the answer 1 the solver returns a model $v$ of the query.

**Lemma 2 (replay as a test of the assumptions).** Under A0-A3 the replay takes the values of the observed run, and there are no mismatches:

$$\hat{s}_i(l) = s_i^\circ(l),\ l \in \operatorname{dom} \hat{s}_i \setminus (L^0 \cup \{X_{32}\}),\ i = \overline{1, m}, \quad |J^m| = 0, \tag{6}$$

where $s_i^\circ$ — the states of the observed run. That is, the replay reproduces the observed run, and no step is a mismatch. Hence a trace with $|J^m| > 0$ refutes one of A0-A3.

*Proof (sketch).* Induction on $i$. By A0, $\hat{s}_{i-1}$ completed by $d'_i$ in (5) agrees with $s_{i-1}^\circ$. The locations that step $i$ changes lie in $Y_i$, $\operatorname{dom} d_i$ or $U_i$ (A1-A3), $y_i(l) = s_i^\circ(l)$ for $l \in Y_i$, and changed bytes of $L^0$ lie in $U_i$ and are never read (A2). A step that leaves $X_{32}$ alone continues at $d_i'(X_{32}) + 4$, the recorded successor, so it is not a gap; a location of $\operatorname{dom} \hat{s}_{i-1}$ outside $Y_i \cup U_i \cup \operatorname{dom} d_i$ keeps its value, so no later pre-value differs.

A disagreement need not appear where an assumption fails, so a mismatch anywhere makes every candidate OBSERVED (Definition 6).

### ***3. Path condition and patterns***

The observed path is encoded as one formula in single-assignment form. Let $R(p)$ and $W(p)$ be the locations that position $p$ reads and writes, bytes by computed addresses; a havoc writes, a conditional write also reads, an access without a computed address reads all bytes written so far and, if it may store, writes all bytes, and position 0 writes the captured bytes. The dependencies $D(p)$ are the last positions before $p$ that write a location of $R(p)$; for a set $E$ of positions, $D(E)$ is the union of $D(p)$ over $p \in E$, $D^*(E)$ is the closure of $E$ under $D$, and $D_x(E) \subseteq D(E)$ keeps the writers of registers, flags and attributes. A write at $p$ creates the version $l^{(p)}$; $l^{(<p)}$ is the version current before $p$, $l^{(-1)}$ the initial one. The unknowns $U(T)$ are $l^{(-1)}$ for every register or flag $l \in R \setminus \{X_{32}\}$ that $d_0$ does not record or $I$ declares, the initial memory $\mathbb{M}^{(-1)}$, and a fresh $u_p^l$ for every location $l$ that $p$ havocs. Every other version is a term over them: $d_0(l)$ for a recorded register or flag outside $I$, the term $a_p(l)$ of the action over the current versions, or the current memory updated by a store, $\mathbb{M}^{(0)}$ holding the captured bytes of $d_0$ outside $I$.

**Definition 4 (path condition).** The path condition up to a position $j$ is the product of the guards of the observed arms and of the value pins:

$$P_j = \prod_{p=0}^{j} g_p \cdot \prod_{k \in A_j} [e_k = o_k], \tag{7}$$

where $g_p \in \{0,1\}$ — the guard of the observed arm at position $p$ as a 0/1 term, equal to 1 for a transition without guard; $A_j = A_j^1 \cup A_j^2 \cup A_j^3 \cup A_j^4$ — the pins at the positions up to $j$, each pin $k$ with a term $e_k$ and an observed value $o_k$: in $A_j^1$, the address term and the computed address of an access; in $A_j^2$, the target term and the recorded successor of an indirect branch; in $A_j^3$, the havoc symbol of a register or flag after a library call and its recorded or known value; in $A_j^4$, the version of a register loaded in a step of $J^r$ and its recorded value; $[e_k = o_k]$ – 1 if $e_k = o_k$ and 0 if not. Loads with only symbolic bytes and results of fallbacks are not pinned; a load with all versions pinned is a pinned load.

The value $P_j(s)$ of (7) on a run $s$ of $M$ takes every version from $s$, extended by $X_{33}$ and the attributes of libc through the deterministic statements of the model (an unconstrained attribute takes a fixed value); likewise $g_p(s)$ and $e_k(s)$. A run $s$ passes the recorded program counters up to $j$ if $s_{i-1}(X_{32}) = d_i'(X_{32})$ for $i = \overline{1, i_j}$. The product $P_j'$ is the same as $P_j$, but with only the guards and the address and target pins, those of $A_j^1$ and $A_j^2$: it leaves free the values loaded or returned by library calls.

Under A0-A3, $P_j(s^\circ) = 1$ for every $j$ (Lemma 2, A3).

**Definition 5 (pattern and candidate).** A pattern $H$ consists of a signature $\hat{a}_1 {*} \hat{a}_2 {*} \cdots {*} \hat{a}_k$ of length $k$, a constraint $F$ and a severity from 1 (LOW) to 4 (CRITICAL); here * stands for any word of actions, and $\hat{a}_r = t_r(z_{r,1}, z_{r,2}, \ldots)$ calls a transition $t_r$ with binders or integers $z_{r,q}$. The embeddings of the signature into the word $w(T)$ are the candidates:

$$C(H) = \{(p_1, \ldots, p_k) \colon p_1 < p_2 < \cdots < p_k, a_{p_r} = \hat{a}_r, r = \overline{1, k}\}, \tag{8}$$

where $a_{p_r} = \hat{a}_r$ — the action $a_{p_r}$ matches $\hat{a}_r$: it calls $t_r$, and its argument number $q$ equals $z_{r,q}$ for every integer $z_{r,q}$. The constraint $F$ is a quantifier-free formula of QF_BV [25] over the binders and the attributes $Y$. A signature has no choice and no repetition, a constraint reads no memory, and a literal that does not fit the width of the other operand is refused. A candidate $c = (p_1, \ldots, p_k) \in C(H)$ has the trigger $j = p_k$. A binder $z_{r,q}$ denotes an integer argument itself, the version $l^{(p_r)}$ if the argument is an attribute $l$ that $t_r$ writes through the parameter $q$, and $l^{(<p_r)}$ if $t_r$ does not write it; an attribute of the constraint that is not a binder denotes its version current after the trigger. $F_c$ is $F$ with these terms, a repeated binder renamed apart with an equality; $F(s, c) \in \{0,1\}$ is the value of $F$ for the values of its binders and attributes on the run $s$ at the positions of $c$. A refused constraint leaves $F_c$ undefined, and a refused signature gives the pattern the verdict 1. A depth-first search enumerates $C(H)$ in increasing order and checks at most 4096 candidates; more are reported as the cap.

In Listing 2, dst is the result of adds_w, a its first operand and size the argument of call_malloc. By AddWithCarry, an unsigned $w$-bit sum carries exactly when its result modulo $2^w$ is smaller than the first operand, so the constraint states that the 32-bit addition wrapped. In a signature, `.` stands for *, and `done` closes it and matches no action.

**Listing 2.** The pattern cwe_190_adds_w_into_malloc (pattern library)

```
pattern cwe_190_adds_w_into_malloc {
    signature {
        adds_w(dst, a, b) .
        call_malloc(size) .
        done
    }
    constraints {
        dst <u (a & 0xffffffff:BV<64>) && size == dst
    }
    severity: HIGH ;
}
```

Whether the regime can hold at $c$ is decided by the query $Q_c$: the condition $P_j = 1$, the formula $F_c$ and the definitions of the versions up to $j$, a formula of QF_ABV over $U(T)$ (Lemma 1(d)). The answer of the solver within the budget is $q(c) \in \{0,1,2\}$: 1 — the query is satisfiable and a model $v$ is found; 0 — it is unsatisfiable; 2 — no answer within the budget, or the constraint is refused.

### ***4. Verdicts and their soundness***

The covered positions $E^v$ are position 0 and the positions $p$ with $1 \le r_p \le 10$ and $i_p \notin J^m$, where $r_p$ is the family at $p$ (0 for a fallback). For a candidate $c$ with the trigger $j$, $E_j^g$, $E_c^F$ and $E_c^t$ are the positions up to $j$ with a guard, those that define the versions in $F_c$, and those that define the registers of the pin terms of $A_j^1$, $A_j^2$ and $A_j^4$. Further, $E^u$ are the accesses without a computed address, $E_j^w$ the fallbacks of branch-class instructions at the positions $p \le j$, $E^d$ the pinned loads, and $E^h$ the stores without a computed address and the memory havocs of fallbacks and library calls. Finally, $v_p(b)$ is the last position before $p$ that writes the byte $b$, or $-1$ if there is none.

The dependency closure $\widehat{K}(c)$ is the closure under $D$ of the positions of $c$ together with $E_j^g$, $E_c^F$ and $E_c^t$; with the pinned positions up to $j$ it forms the causal chain of $c$. The used positions $K'(c)$ are those of $E_c^F$ and $E_c^t$ and the writers $D_x(\widehat{K}(c))$ of the registers, flags and attributes that $\widehat{K}(c)$ reads. The positions $\check{K}(c)$ that read unobserved memory are those of $K'(c) \setminus E^d$ that read a byte $b \notin I$ with $v_p(b) = -1$ or $v_p(b) \in E^h$. A pinned access thus brings in the dependencies of its address, not of its data.

**Definition 6 (support and verdicts).** For a candidate $c$ with the trigger $j$, the number of violations of support is:

$$N(c) = \left|\widehat{K}(c) \setminus E^v\right| + \left|\widehat{K}(c) \cap E^u\right| + \left|\check{K}(c)\right| + \left|E_j^w\right|, \tag{9}$$

where the four terms count the uncovered positions of the chain, its accesses without a computed address, its reads of unobserved memory and the fallbacks of branch-class instructions up to $j$. The candidate is supported when $N(c) = 0$. The verdict of $c$ is:

$$V(c) = \begin{cases} 2, & |J^m| > 0, \\ 1, & |J^m| = 0, q(c) = 2, \\ 0, & |J^m| = 0, q(c) = 0, \\ 2 + [N(c) = 0], & |J^m| = 0, q(c) = 1, \end{cases} \tag{10}$$

where 3, 2, 1, 0 — the verdicts VERIFIED, OBSERVED, UNKNOWN and UNREACHABLE; $q(c)$ — the answer of the solver; $[N(c) = 0]$ – 1 if $N(c) = 0$, that is, if the candidate is supported, 0 if not. The verdict 3 comes with the witness, the values of $v$ on $U(T)$: the inputs, unrecorded registers, bytes read by the chain and havoc symbols.

The verdict of a pattern with an accepted signature is the largest verdict of its checked candidates, $V(H) = \max_c V(c)$, and at least 1 when $|C(H)| > 4096$. A pattern without candidates and with an accepted signature has no verdict.

The numerical order only decides which verdict a pattern shows first; in what is established, 1 lies below every verdict, 2 below 3, and 3 and 0 are maximal (Tabl. 1).

*Table 1.* Verdicts of a candidate

| Verdict | What is established | Action of the analyst |
| --- | --- | --- |
| 3 (VERIFIED) | a run from the observed initial state changed in the witness values (inputs, unrecorded registers, library outcomes) follows the path to the trigger and meets the constraint (Theorem 1(b)) | reproduce the run |
| 0 (UNREACHABLE) | no run that agrees with the recorded initial state outside the declared inputs, follows the path to the trigger and agrees with its pins meets the constraint (Theorem 1(a)) | close the candidate for this path |
| 2 (OBSERVED) | the trace contradicts the model, or a model rests on unchecked semantics, addresses, memory or control transfer | inspect by hand |
| 1 (UNKNOWN) | budget, language or cap not sufficient | raise the budget or rewrite the pattern |

**Theorem 1 (soundness).** Let $c$ be a candidate of a pattern $H$ with the trigger $j$. Then the first implication holds under A1-A4 and the clause $x_i = M(d'_i(X_{32}))$ of A0 (part (a)), and the second under A0-A4 (part (b)):

$$V(c) = 0 \Rightarrow P_j(s) \cdot F(s, c) = 0, \quad V(c) = 3 \Rightarrow P'_j(s^v) \cdot F(s^v, c) = 1, \tag{11}$$

where $s$ — any run of $M$ that starts from a state equal to $d_0$ on $\operatorname{dom} d_0 \setminus I$ and passes the recorded program counters up to step $i_j$; $v$ — the model of $Q_c$ returned by the solver; $s^v$ — the run of $M$ from $s_0^v$ in which every library call up to step $i_j$ gives the locations that it leaves unconstrained the values of their havoc symbols in $v$, and which passes the recorded program counters up to step $i_j$; $s_0^v$ — the state with $v(l^{(-1)})$ at every register or flag $l$ with $l^{(-1)} \in U(T)$, $v(\mathbb{M}^{(-1)})(l)$ at every byte $l \in I$ and $s_0^{\circ}(l)$ at every other location; the registers outside $\mathbb{S}$ are as in $s^{\circ}$. That is, a UNREACHABLE candidate meets its constraint on no run that starts as recorded and follows the observed path with its pins, and a verified candidate meets it on the witness run, which follows the path.

*Proof (sketch).* (a) Let a run $s$ as in (11) have $P_j(s) \cdot F(s, c) = 1$, and let $v^s$ take the values of the run: $v^s(l^{(-1)}) = s_0(l)$, $v^s(\mathbb{M}^{(-1)})$ is the memory of $s_0$, and $v^s(u_p^l)$ is the value of $l$ after position $p$ in the extended run. By induction on $p = \overline{0, j}$ (at $p = 0$ by $s_0(l) = d_0(l)$, $l \in \operatorname{dom} d_0 \setminus I$), every version takes in $v^s$ the value of the run at its position, for memory outside $L^0$, which is never read (A2). A location read through $l^{(<p)}$ was last changed by a position whose write set contains it (A1-A3); a covered action computes the same function in the encoding (A0, A3b); a call (A2), a fallback (A1, (4)) or an event leaves free every location that it may change. So $P_j(s) = 1$ gives the guards and the pins, and $F_c$ takes the values of the run; thus $v^s$ satisfies $Q_c$, and by A4 $q(c) \neq 0$. (b) The verdict 3 gives $|J^m| = 0$, $N(c) = 0$ and a model $v$ of $Q_c$. By induction along $s^v$, covered steps, fallbacks and calls continue as in the trace (A3; A1 with $|E_j^w| = 0$; A2), and guards and pinned terms read only versions defined in $K'(c)$. A register read in $\widehat{K}(c)$ has its last writer in $K'(c)$ or a recorded (A0) or witness initial value. A byte read in $K'(c)$ is an input (valued by $v$, also after a library havoc), captured, last stored in $\widehat{K}(c)$ at a computed address, or fixed by a pinned load, since $|\check{K}(c)| = 0$, and a covered position computes what the encoding computes. Hence $s^v$ passes the recorded program counters, $P'_j(s^v) = 1$, and $F_c$ has the same values on $s^v$ as in $v$.

Part (a) needs only this clause of A0, not consistency or coverage, since the encoding over-approximates outside the covered families; part (b) needs exactness only on the closure $\widehat{K}(c)$ of (9). With $s = s^{\circ}$, the proof of (a) also shows that under A0-A3 the observed run satisfies the hypothesis of Lemma 1(b). A refutation says less the more the trace records: a declared input keeps its recorded value where the path pins it, as at a computed address. A witness may choose an unrecorded library outcome allowed by A2 and register values that no caller produces, so $s^{v}$ need not be reachable from the program entry; on flat memory a real run may still fault, as at a null dereference.

For the same $S(T)$, accepting more families as covered or raising the budget keeps the verdicts 3 and 0 and may turn 2 into 3 and 1 into any verdict, if a definite answer of the solver does not change when the budget grows (assumption A5). Full proofs are in the supplementary material.

## ***5. Implementation and experiments***

A trace $T$ is verified with a set of patterns and a solver budget per query (10 s by default) in six steps (Fig. 1): parsing, lowering, replay and encoding (Steps 1-4); solving, with one check of $P_n$ and the verdict (10) for every checked embedding; and the report (Steps 5-6).

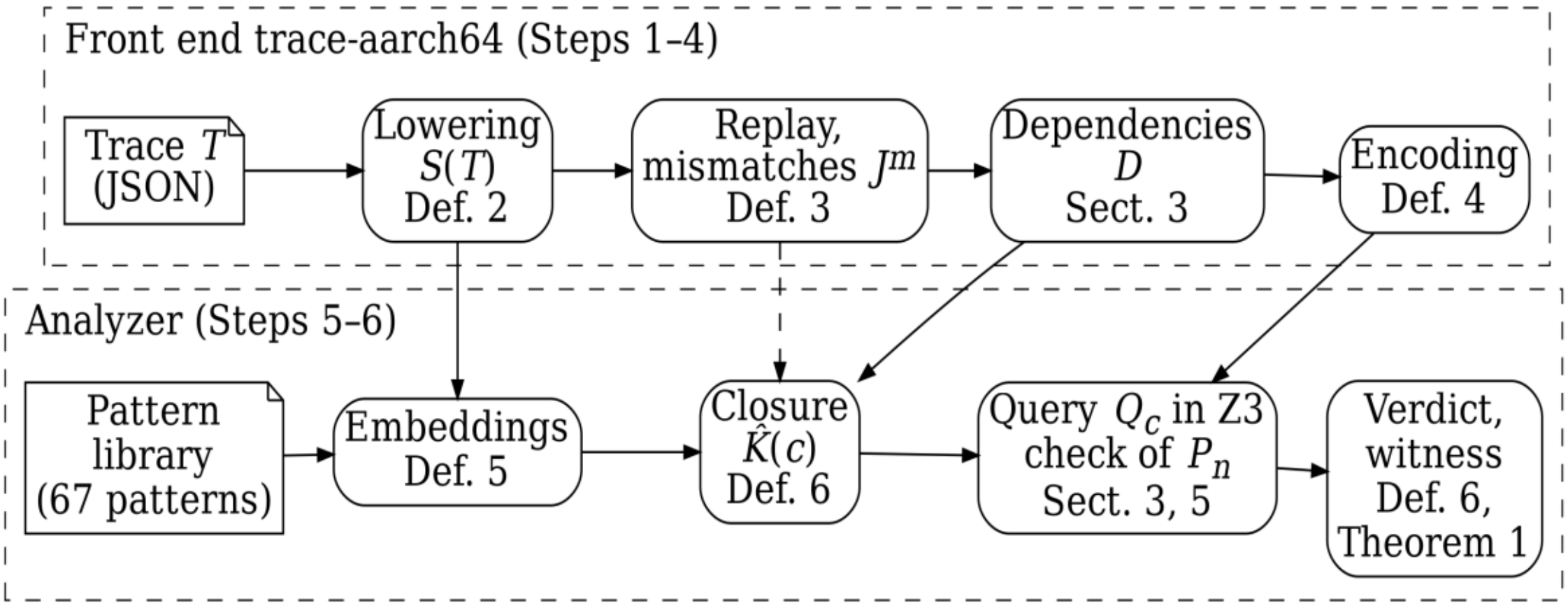

*Fig. 1.* Data flow of the verification of a trace

The solver receives a reduced query $\tilde{Q}_c$. It lacks the definitions that nothing reads and, once a model of $P_n$ is found, the assertions of $P_j$ that share no unknowns with the constraint of $c$, the witness terms, the inputs and the bytes that the chain reads, fixed before solving. If every read has a constant address, it also lacks the unread stores of captured bytes. Let $\tilde{q}(c) \in \{0,1,2\}$ be the answer of the solver for the reduced query, with the same meaning as $q(c)$. A model of $Q_c$ satisfies $\tilde{Q}_c$, so the answer 0 carries over to $Q_c$; a model of $\tilde{Q}_c$ completed by a model of $P_n$ satisfies $Q_c$. The reported verdict is (10) with $\tilde{q}(c)$ in place of $q(c)$, and $v$ in (11) is the reported model completed with the values of the observed run, a model of $P_n$ under A0-A3; so (11) holds for the reported verdicts.

SAPLE implements the method that performs Steps 1-4, and the analyzer Steps 5-6 with the solver Z3 4.16 [11]. The library has 67 patterns: 17 for CWE-190 (6 of them LOW-severity flag observations, not vulnerabilities on their own), 16 for CWE-122, 17 for CWE-416, 16 for CWE-476 and 1 for CWE-367. Runs used an Apple M4 Pro 48GB laptop.

*E1, E2 (A3).* In differential testing as in [20], each of 7,540 cases of 144 mnemonics was executed natively and evaluated by the interpreter on 34 to 3,600 input states: 14,105,690 comparisons gave no mismatch, and all 13 deliberately wrong pairings were detected. For 36,444 pre-states of 508 lowered forms, Z3 confirmed that the post-state of the interpreter satisfies the encoding and that its negation is unsatisfiable. With confidence 0.95, no error in $n$ independent cases bounds the error rate of a case by $1 - 0.05^{1/n}$ [27], that is, by 0.06—13.9 % per family and 4.6 % per form. E1, E2 and E5 used an earlier build with the same lowered families but older replay and verdict rules; E5 re-run with the current verdict decision gave the same verdicts and chain lengths.

*E3 (verdicts).* The 19 traces (68 steps) form five groups: A, the running example and eight partial-state traces labelled with a weakness class; B, three full-format traces without an anomalous regime; C, one trace with the unsupported umov in every chain; V, two variants of the running example that record the word 0x10, so the size does not wrap, one with the carry check b.hs; T, four unit-test traces. The replay found 60 verified, 4 unknown, 2 unsupported and 2 mismatch steps; the inconsistent trace has no candidate (Tabl. 2).

*Table 2.* Patterns per verdict (flag observations in brackets; last column — candidates; T — unit-test traces)

| Group | Traces | VERIFIED | OBSERVED | UNKNOWN | UNREACHABLE | Candidates |
|---|---|---|---|---|---|---|
| A | 9 | 6 (7) | 0 (0) | 0 (0) | 20 (1) | 34 |
| B | 3 | 0 (0) | 0 (0) | 0 (0) | 18 (2) | 22 |
| C | 1 | 0 (0) | 2 (2) | 0 (0) | 1 (0) | 5 |
| V | 2 | 2 (4) | 0 (0) | 0 (0) | 12 (0) | 18 |
| T | 4 | 1 (1) | 0 (0) | 0 (0) | 1 (1) | 4 |

On groups A and V every verdict of a class pattern agrees with what the recorded run implies: VERIFIED for a regime that holds on it or is reachable for other values of the declared inputs, UNREACHABLE for an excluded one; nothing is VERIFIED on group B. Against the labels, a pattern of the labelled class is VERIFIED on 5 of 8 partial-state traces, at severity 2 or more on 2 of 8 (95 % intervals [0.24, 0.91] and [0.03, 0.65]). The rates measure the labels as much as the method: three labels name a regime absent from the recorded run, and toctou shows only the necessary condition of CWE-367.

On the running example, whose recorded word 0xffffffc0 wraps the sum to 0, cwe_190_adds_w_into_malloc and cwe_122_store_past_allocation are VERIFIED: $\tilde{q}(c) = 1$ and $N(c) = 0$, so $V(c) = 3$. With the carry check, the fall-through of b.hs before the triggers states that the sum did not carry, so $\tilde{q}(c) = 0$ and both are UNREACHABLE, $V(c) = 0$; without it, both are VERIFIED with the witness words 0xc0c0c0c0ffffffc0 and 0xc1c1c1c1ffffffc1. The flag observations are VERIFIED on both variants, as their trigger precedes the guard; group C has four OBSERVED candidates. Each query took at most 3 ms; re-solving the saved queries gave the same answers.

*E4 (witnesses).* All 14 VERIFIED candidates with witness inputs were VERIFIED again with the witness written into the trace; ten witnesses differ from the recorded run. The model thus accepts its own witness; whether the processor reproduces it was not tested.

*E5 (cost).* The verification terminates, as the solver is called once for $P_n$ and at most twice per candidate, each call within the budget; the model and the encoding are linear in the size $|T|$ of the trace, and Steps 2—4 take time $O(n|T|)$. On straight-line traces of 300, 900 and 2,700 steps, translation took 0.028, 0.160 and 1.29 s (growth exponents 1.58 and 1.90) and analysis 17.9, 69.3 and 391.6 s (exponents 1.23 and 1.58). The CWE-367 pattern, with embeddings quadratic in the number of load-store pairs, reaches the cap and takes 99—100 % of the solver time; the reduction cuts the mean query to 49 %, 35 % and 24 % of the encoding.

*Threats to validity.* The traces are short, hand-written or synthetic, none from a compiled program. The partial-state traces and two traces of group B declare no input, and the third pins every access, so recorded values and pins decide their verdicts. Libc keeps one allocation and one release, so a regime that involves an older block is invisible, and a read after free, calloc or a copy supports VERIFIED only if it is pinned, symbolic or rewritten. A3 is tested for the forms of E1 and E2, not for bl, blr, br, ret, adr, adrp or library calls, and is not proved.

## Conclusions

This work shows how to decide from a recorded trace of one run of ARM 64-bit machine code whether an anomaly described as a pattern, such as integer overflow or out-of-bounds heap access, can occur on its path. We turn the trace, with full or partial machine states, into an algebraic model whose questions a solver decides; unsupported instructions are allowed any result. Replaying the trace tests most assumptions behind the proofs. As a result, under these assumptions, the method gives two kinds of proved conclusion about the observed execution path: either the anomaly cannot occur on runs that start as recorded apart from the declared inputs and follow this path, or it can, and an input that triggers it (a witness) is produced. Unproved findings are reported separately. On 19 synthetic test traces, the conclusions checked against the recorded runs agreed with them, and no anomaly was confirmed on harmless traces. In the future, we will model several heap blocks, not one, and analyze traces of compiled programs.

## Список використаної літератури